\documentclass[aps,prd,reprint,superscriptaddress,nofootinbib,floatfix]{revtex4-2}

\usepackage{amsmath,amssymb,mathtools}
\usepackage{graphicx}
\usepackage{bm}
\usepackage{microtype}
\usepackage[hidelinks]{hyperref}

\begin{document}

\title{Gravitational Freezing and Reconnection in Vacuum Spacetimes with Killing Symmetry}

\author{Xuwei Zhang}
\email{xwzhang@henu.edu.cn}
\affiliation{School of Physics and Electronics, Henan University, Kaifeng, Henan 475004, China}
\author{Muhammad Ahmad}
\email{ahmad@xao.ac.cn}
\affiliation{State Key Laboratory of Radio Astronomy and Technology, Xinjiang Astronomical  Observatory, Chinese Academy of Sciences, Urumqi 830011, China}
\affiliation{School of Astronomy and Space Science, University of Chinese Academy of Sciences, Beijing  100049, China}
\author{Xiaofeng Yang}
\email[Corresponding author: ]{xfyang@henu.edu.cn}
\affiliation{School of Physics and Electronics, Henan University, Kaifeng, Henan 475004, China}

\date{\today}

\begin{abstract}
Recent studies have established the conditions for gravitational freezing and proposed a mechanism for gravitational reconnection. Motivated by these studies, we construct a vacuum model of gravitational reconnection with translational Killing symmetry in general relativity, to avoid the ambiguity in choosing a tetrad. Under this symmetry, the projected field lines in the transverse plane follow contours of the Killing norm. The Killing norm has a saddle point in our initial data, which satisfy the vacuum Einstein constraints. We trace two field lines along which the Killing norm takes the same fixed value. Our numerical evolution shows that the lines exchange connections as the value at the saddle rises above this threshold. This result demonstrates that the evolution of spacetime geometry alone can drive gravitational reconnection in vacuum.
\end{abstract}

\maketitle

\section{Introduction}

In ideal magnetohydrodynamics (MHD), magnetic field lines move with the plasma. If two fluid elements initially lie on the same magnetic field line, they remain on the same field line as they move. This is known as flux freezing \cite{Newcomb1958}. If ideal transport fails locally, each element may instead become connected to a different fluid element. This change in field-line connectivity is called magnetic reconnection \cite{PriestForbes2000}. It can occur locally even when the surrounding plasma remains nearly ideal \cite{Hesse1988,HornigPriest2003}. Magnetic reconnection can convert magnetic energy into plasma kinetic and thermal energy. It plays an important role in solar flares, magnetospheric substorms, laboratory fusion plasmas, and high-energy astrophysical flows \cite{Yamada2010,Ji2022,Guo2024}.

A common model of magnetic reconnection combines a two-dimensional magnetic field in the $xy$ plane with a perpendicular component along $z$ called the guide field \cite{Vasyliunas1975,PontinPriest2022}. At any given time, all three components depend only on $x$ and $y$, so the field is invariant under translations along $z$. In the $xy$ projection of the field lines, two curves separating regions of different connectivity form an X. Their intersection is called the X point. The in-plane field vanishes there, but the guide field keeps the total magnetic field nonzero \cite{Pontin2011}. If the electric field also has a nonzero $z$ component there, then $E_i B^i=E_z B^z\ne0$. No frame exists in which the electric field vanishes, so ideal transport fails \cite{Schindler1988}. Asenjo and Comisso \cite{AsenjoComisso2015} extended the notion of magnetic connection to nonideal relativistic plasmas. They showed that connections defined by the combined electromagnetic and fluid fields are preserved in the absence of dissipation.

Electromagnetic analogies help us understand gravity in general relativity. Examples include gravitoelectromagnetism \cite{CostaNatario2014} and the tendex and vortex lines associated with the electric and magnetic parts of the Weyl tensor, respectively \cite{Owen2011,Nichols2011}. These approaches help us visualize spacetime curvature and frame dragging. Recently, Asenjo, Winkler, and Comisso \cite{Asenjo2026} extended flux freezing from MHD to gravity. They used a two-form to represent the gravitational field strength. Its integral over a surface gives the gravitational flux through it. They showed that if the gravitational field satisfies an ideal Ohm-type condition, the flux through any surface carried by the flow is conserved. Two points initially on the same gravitational field line then remain connected as they move with the flow. Comisso and Asenjo \cite{Comisso2026} then studied how the breakdown of flux freezing can change field-line connectivity and derived measures of the gravitational reconnection rate.

Both studies use the tetrad formulation of general relativity. The one-form dual to each tetrad basis vector serves as a gravitational vector potential and defines a corresponding field strength. The metric alone does not fix the tetrad. Even in fixed coordinates, a local Lorentz transformation that varies from point to point can change the field strengths while preserving the metric \cite{Villatoro2026}. To compare field lines at different times, we must specify how we choose the tetrad. We can then distinguish changes in connectivity due to the evolving geometry from those due to a change of tetrad.

The choice of tetrad affects which field lines we trace. We also need to identify a physical mechanism that can change their connections. In a plasma, resistivity, electron inertia, and pressure-tensor effects can break magnetic flux freezing \cite{Yamada2010,Liu2025}. In general relativity, gravity is encoded in spacetime geometry, which can evolve even in the absence of matter. We therefore study vacuum spacetimes to determine whether this evolution alone can break gravitational flux freezing and drive gravitational reconnection. With no plasma to define a rest frame, we examine whether there is a family of observers for whom the gravitational electric field vanishes. This is the ideal Ohm-type condition for gravity.

To remove the ambiguity in the choice of gravitational potential, we consider vacuum spacetimes with a spacelike translational Killing vector $K$. We fix its normalization, write $l=\sqrt{K_\mu K^\mu}$, and define
\begin{equation}
 \mathcal{A}=\frac{K_\mu}{l}\,\mathrm dx^\mu,\qquad \mathcal{F}=\mathrm d\mathcal{A}.
 \label{eq:intro_F}
\end{equation}
The metric and $K$ fix this potential independently of how we complete the tetrad. In coordinates adapted to $K=\partial_z$, the field lines project onto contours of $l$ in the $xy$ plane. A saddle of $l$ gives the projected field an X point. A twist of the Killing orbits can sustain an axial field there, much as a guide field does in MHD.

We construct initial data that satisfy the Einstein constraints and evolve them according to the vacuum Einstein equations. On the initial slice, $l$ has a saddle point in the transverse plane. We introduce a localized twist near the saddle and choose the extrinsic curvature so that space initially expands along the symmetry direction. This expansion raises the value of $l$ at the saddle. In the presence of both expansion and twist, no observer near the initial saddle can measure a vanishing gravitational electric field. Ideal transport therefore fails in this region. To test whether the connections also change, we follow the motion of reference points and trace the field lines during the numerical evolution. As the vacuum geometry evolves, two field lines exchange connections, demonstrating gravitational reconnection.

Section~\ref{sec:freezing} relates the field lines to flux transport. We construct the initial data in Sec.~\ref{sec:initial} and follow the connections during the evolution in Sec.~\ref{sec:evolution}. Section~\ref{sec:conclusion} summarizes our results.


\section{Gravitational Flux Freezing}
\label{sec:freezing}

We briefly review the theory of gravitational field-line freezing and reconnection developed in Refs.~\cite{Asenjo2026,Comisso2026}. We then apply this theory to vacuum spacetimes with translational symmetry. Using the associated Killing vector, we select the gravitational potential and show that the Killing norm serves as a flux function for the gravitational field.

We set Newton's constant and the speed of light to unity and use metric signature $(-,+,+,+)$. Hatted Greek indices $\hat{\alpha},\hat{\beta},\ldots$ denote tetrad components. Spacetime indices $\mu,\nu,\ldots$ run over $(t,x,y,z)$, spatial indices $i,j,\ldots$ over $(x,y,z)$, and transverse indices $I,J$ over $(x,y)$. Indices $a,b,\ldots$ run over $(t,x,y)$ on the space of Killing orbits. We sum over repeated indices.

\subsection{Field strength from a Killing vector}

In electrodynamics the field strength is the exterior derivative of the potential, $F^{\mathrm{EM}}=\mathrm d A^{\mathrm{EM}}$. In the tetrad formulation used here, each of the four one-forms dual to the tetrad basis vectors plays the role of a gravitational vector potential. The basis vectors $\mathcal A^\mu{}_{\hat\alpha}$ form an orthonormal tetrad and satisfy
\begin{equation}
 \mathcal{A}^\mu{}_{\hat{\alpha}} \mathcal{A}^\nu{}_{\hat{\beta}} g_{\mu\nu}
 =\eta_{\hat{\alpha}\hat{\beta}},
 \label{eq:coframe_metric}
\end{equation}
where $\eta_{\hat\alpha\hat\beta}$ is the Minkowski metric. Writing the dual one-forms as $\mathcal A^{\hat\alpha}=\mathcal A^{\hat\alpha}{}_\mu\,\mathrm dx^\mu$, we obtain the four corresponding field strengths,
\begin{equation}
 \begin{aligned}
 \mathcal{F}^{\hat{\alpha}}&=\mathrm d\mathcal{A}^{\hat{\alpha}},\\
 \mathcal{F}^{\hat{\alpha}}{}_{\mu\nu}
 &=\partial_\mu\mathcal{A}^{\hat{\alpha}}{}_\nu
 -\partial_\nu\mathcal{A}^{\hat{\alpha}}{}_\mu .
 \end{aligned}
 \label{eq:coframe_F}
\end{equation}

A local Lorentz transformation preserves Eq.~\eqref{eq:coframe_metric}. If the transformation varies from point to point, however, the derivatives in Eq.~\eqref{eq:coframe_F} also act on the transformation matrix. The resulting field strengths can differ for the same spacetime geometry. Even in flat spacetime, a position-dependent rotation of a Cartesian tetrad can therefore produce a nonzero $\mathcal{F}^{\hat{\alpha}}$. To compare field lines at different times, we need a geometric prescription for choosing the potential throughout the evolution.

In the spacetimes considered here, translational symmetry singles out a spatial direction for one leg of the tetrad. Let $K$ be the spacelike Killing vector that generates the translations and $l$ its norm,
\begin{equation}
 (\mathcal L_K g)_{\mu\nu}=0,\qquad l\equiv\sqrt{K_\mu K^\mu}.
 \label{eq:killing_def}
\end{equation}
The Lie derivative $\mathcal L_K g$ measures the change in the metric under the translations generated by $K$. To express this symmetry in coordinates, we take $z$ to be the parameter along each orbit and keep $t,x,y$ constant along it. Then $K=\partial_z$, and the Killing equation reads $\partial_z g_{\mu\nu}=0$.

Along an orbit, a coordinate interval $\mathrm dz$ has proper length $l|\mathrm dz|$, with $l=\sqrt{g_{zz}}$. The symmetry makes $l$ constant along each orbit. The same coordinate interval can nevertheless have different proper lengths at different transverse positions or at different times.

The coordinate vector $\partial_z$ thus points in the required direction but need not have unit norm. To satisfy Eq.~\eqref{eq:coframe_metric}, we choose $K^\mu/l$ as the corresponding tetrad vector. Since this is a unit spacelike vector, lowering its index gives the dual one-form. We use this one-form as our gravitational potential,
\begin{equation}
 \mathcal{A}_\mu\equiv\frac{K_\mu}{l},\qquad
 \mathcal{A}_\mu\mathcal{A}^\mu=1,\qquad \mathcal{F}\equiv\mathrm d\mathcal{A},
 \label{eq:def}
\end{equation}
where $K_\mu=g_{\mu\nu}K^\nu$. The metric and $K$ fix this potential and its field strength independently of the other three tetrad legs. We restrict attention to this field and suppress its tetrad index below.

In the adapted coordinates, $K_\mu=g_{\mu z}$, so Eq.~\eqref{eq:def} gives
\[
 \mathcal A_z=l,\qquad \mathcal A_a=\frac{g_{az}}{l},
 \qquad a\in\{t,x,y\}.
\]
The potential depends on the length scale $l$ and on the cross terms $g_{az}$ in the metric. To separate their contributions to the field strength, we complete the square in $\mathrm dz$ and write the metric locally in Kaluza--Klein form \cite{Geroch1971,Moncrief1986},
\begin{equation}
 \mathrm ds^2=q_{ab}\,\mathrm dx^a\mathrm dx^b
 +l^2(\mathrm dz+\beta)^2,
 \label{eq:KK_metric}
\end{equation}
where
\begin{equation}
\begin{aligned}
 q_{ab}&=g_{ab}-\frac{g_{az}g_{bz}}{g_{zz}}, & l&=\sqrt{g_{zz}},\\
 \beta&=\beta_a\,\mathrm dx^a, & \beta_a&=\frac{g_{az}}{g_{zz}}.
\end{aligned}
 \label{eq:adapted}
\end{equation}

The orthogonality condition $K_\mu\,\mathrm dx^\mu=0$ gives a geometric interpretation of the connection one-form $\beta$. For a given displacement $\mathrm dx^a$, the change in $z$ required to keep the displacement orthogonal to $K$ is
\[
 \mathrm dz=-\beta_a\,\mathrm dx^a.
\]
For such displacements the last term of Eq.~\eqref{eq:KK_metric} vanishes, and $q_{ab}$ gives the squared interval.

The same decomposition gives $K_\mu\,\mathrm dx^\mu=l^2(\mathrm dz+\beta)$. The potential in Eq.~\eqref{eq:def} therefore takes the form
\begin{equation}
 \mathcal{A}=l(\mathrm dz+\beta).
 \label{eq:potential_KK}
\end{equation}
Taking the exterior derivative gives
\begin{equation}
 \mathcal{F}=\mathrm dl\wedge(\mathrm dz+\beta)+l\,\mathrm d\beta.
 \label{eq:Fsplit}
\end{equation}

The first term in Eq.~\eqref{eq:Fsplit} comes from variations of $l$ in space and time. The second is due to the curvature $\mathrm d\beta$ of the connection, which measures the twist of the Killing orbits.

To see the spatial effect of this twist, consider a curve at fixed $t$ whose tangent is everywhere orthogonal to $K$. Suppose its projection onto the $xy$ plane is a simple closed curve. After one circuit of the projection, the orthogonality condition and Stokes' theorem give
\[
 z_{\rm end}-z_{\rm start}=-\oint\beta=-\int\mathrm d\beta,
\]
where the surface integral is over the region enclosed by the projection. If the integral is nonzero, the spatial curve returns to the same Killing orbit at a different point.

This offset is independent of where we place the origin of $z$ on each orbit. Under $z'=z+\lambda(t,x,y)$, the connection changes to $\beta'=\beta-\mathrm d\lambda$, leaving both $\mathrm dz+\beta$ and $\mathrm d\beta$ unchanged. In particular, $\mathrm d\beta$ can be nonzero at a point where $\beta$ vanishes. We use this property in Sec.~\ref{sec:initial} to sustain an axial field at a saddle of $l$.

\subsection{Transport of gravitational flux}

In ideal relativistic MHD, the plasma flow preserves the magnetic connections between fluid elements \cite{Pegoraro2012,Pegoraro2016,AsenjoComisso2017}. The plasma four-velocity $u^\mu$ satisfies $u^\mu F^{\mathrm{EM}}_{\mu\nu}=0$, so the electric field vanishes in the plasma rest frame.

In vacuum there is no plasma to select a rest frame. To test whether the field in Eq.~\eqref{eq:def} admits ideal transport, we seek a smooth, future-directed vector field $u^\mu$ satisfying~\cite{Comisso2026}
\begin{equation}
 u^\mu\mathcal{F}_{\mu\nu}=0,\qquad u_\mu u^\mu<0.
 \label{eq:frozen}
\end{equation}
The first condition means that observers moving with the flow measure zero gravitational electric field. The second ensures that the flow lines are timelike and hence can serve as observer worldlines. We parametrize each flow line by $\tau$, so that $u^\mu=\mathrm dx^\mu/\mathrm d\tau$. If $u$ is normalized to a four-velocity, $\tau$ is proper time.

Let $\mathcal S(\tau)$ be an oriented two-surface carried by this flow. The gravitational flux through it is
\[
 \Phi(\tau)=\int_{\mathcal S(\tau)}\mathcal F .
\]
The surface may stretch or bend as it moves, and the field strength itself may change with time.

The Lie derivative $\mathcal L_u\mathcal F$ accounts for both effects when we compare the field on successive surfaces. As in the proof of magnetic flux freezing \cite{GrallaJacobson2014,Markakis2017}, we use Cartan's identity to write
\begin{equation}
 \mathcal L_u\mathcal{F}=\mathrm d(\iota_u\mathcal{F})+\iota_u(\mathrm d\mathcal{F}).
 \label{eq:cartan}
\end{equation}
Here $(\iota_u\mathcal F)_\nu=u^\mu\mathcal F_{\mu\nu}$ vanishes by Eq.~\eqref{eq:frozen}. The second term also vanishes because $\mathcal F=\mathrm d\mathcal A$ implies $\mathrm d\mathcal F=0$.

The rate of change of the flux is therefore
\begin{equation}
 \frac{\mathrm d\Phi}{\mathrm d\tau}
 =\int_{\mathcal{S}(\tau)}\mathcal L_u\mathcal{F}=0.
 \label{eq:flux_freezing}
\end{equation}
Thus every surface carried by an ideal flow retains its gravitational flux. This is gravitational flux freezing \cite{Asenjo2026}.

To identify regions where ideal transport fails, consider the restriction that Eq.~\eqref{eq:frozen} places on the field strength. In the local rest frame of an observer satisfying this equation, $\mathcal F$ has only spatial components. Its wedge product with itself must vanish, since there are only three independent spatial directions. Hence
\[
 \mathcal F\wedge\mathcal F\ne0
\]
is sufficient to rule out ideal transport. No observer at such a point can measure zero gravitational electric field.

This test uses only the local field strength. To establish whether the field lines passing through the region actually change their connections, we must trace them at different times.

\subsection{The Killing norm as a flux function}

To determine the transverse projection of a field line, we first relate $\mathcal F$ to the Killing vector $K$. The contraction of the potential in Eq.~\eqref{eq:def} with $K$ gives the Killing norm,
\[
 \iota_K\mathcal A=\mathcal A_\mu K^\mu
 =\frac{K_\mu K^\mu}{l}=l.
\]
The translations generated by $K$ preserve both the metric and $K$ itself. They therefore preserve the potential constructed from them, so $\mathcal L_K\mathcal A=0$. Applying Cartan's identity to $\mathcal A$ gives
\[
 \iota_K\mathcal F
 =\mathcal L_K\mathcal A-\mathrm d(\iota_K\mathcal A)
 =-\mathrm dl .
\]
This identity holds in any coordinates. Since $(\iota_K\mathcal F)_\mu=K^\nu\mathcal F_{\nu\mu}$, antisymmetry gives $\mathcal F_{\mu\nu}K^\nu=\partial_\mu l$. In coordinates adapted to $K=\partial_z$ this becomes
\begin{equation}
 \mathcal{F}_{\mu z}=-\mathcal{F}_{z\mu}=\partial_\mu l.
 \label{eq:identity}
\end{equation}
In particular, $\mathcal F_{xz}=\partial_x l$ and $\mathcal F_{yz}=\partial_y l$ determine the two transverse components of the gravitational magnetic field.

We call a spacelike hypersurface of constant $t$ a spatial slice and denote its future-directed unit normal by $n^\mu$. Observers moving along $n^\mu$ measure the gravitational magnetic field $\mathcal B^\mu=n_\lambda\,{}^*\mathcal F^{\mu\lambda}$, where the star denotes the spacetime Hodge dual. The gravitational field lines are the integral curves of this field on the slice. With spatial metric $\gamma_{ij}$ and orientation $(x,y,z)$, Eq.~\eqref{eq:identity} gives
\begin{equation}
\begin{aligned}
 \sqrt{\gamma}\,(\mathcal B^x,\mathcal B^y,\mathcal B^z)
 &=(\mathcal F_{yz},\mathcal F_{zx},\mathcal F_{xy})\\
 &=(\partial_y l,-\partial_x l,\mathcal F_{xy}),
\end{aligned}
 \label{eq:fieldline_vector}
\end{equation}
where $\gamma=\det(\gamma_{ij})$. Since $l$ is independent of $z$, its derivative along a field line satisfies
\[
 \mathcal B^i\partial_i l
 =\frac{\partial_y l\,\partial_x l-\partial_x l\,\partial_y l}
 {\sqrt{\gamma}}=0.
\]
A field line through a point with $l=c$ thus projects onto a contour $l=c$ in the $xy$ plane. This geometric relation holds even where ideal transport fails.

To compare connections on successive slices, we also need to follow the motion of the reference points. Their tangent $u^\mu$ need not coincide with the normal $n^\mu$ used to define the magnetic field. Contracting the ideal transport condition with $K^\nu$ and using $\mathcal F_{\mu\nu}K^\nu=\partial_\mu l$ gives
\begin{equation}
 u^\mu\mathcal{F}_{\mu\nu}=0\quad\Longrightarrow\quad
 u^\mu\partial_\mu l=0.
 \label{eq:l_advected}
\end{equation}
Equation~\eqref{eq:fieldline_vector} implies that $l$ is constant along a field line at a given time. Equation~\eqref{eq:l_advected} implies that $l$ is constant along the trajectory of a point moving with an ideal flow. We use the latter property to locate the reference points on $l=c$ on successive slices, then check both conditions in Eq.~\eqref{eq:frozen} along their trajectories.

If a smooth ideal flow exists in a neighborhood of the entire field-line segment joining two points, the points remain connected. To see this, choose $t$ as the flow parameter so that $u^t=1$. The flow then maps one slice to the next and preserves the spatial two-form because $\mathcal L_u\mathcal F=0$. Wherever the magnetic field is nonzero, the relation $\mathcal B^i\mathcal F_{ij}=0$ fixes the direction of the field line. The flow therefore carries the original segment into a field-line segment joining the same moving points.

If ideal transport holds only near the two endpoints, they can retain the same value of $l$ and still lose their connection. The contour $l=c$ can have several disconnected branches. Let $l_s(t)$ denote the value of $l$ at the saddle. The separatrices lie on the contour $l=l_s(t)$ and form an X at the saddle, separating regions of different connectivity. As $l_s(t)$ rises through the fixed threshold $c$, the branches of $l=c$ can exchange connections.

At the saddle, $\partial_x l=\partial_y l=0$ and the field is purely axial if it is nonzero. With $\mathcal A_I=l\beta_I$, its remaining component follows from
\begin{equation}
\begin{aligned}
 \mathcal F_{xy}&=\partial_x(l\beta_y)-\partial_y(l\beta_x),\\
 \left.\mathcal F_{xy}\right|_{\rm saddle}
 &=\left.l(\partial_x\beta_y-\partial_y\beta_x)\right|_{\rm saddle}.
\end{aligned}
 \label{eq:bz_saddle}
\end{equation}

At the saddle the terms involving transverse derivatives of $l$ vanish. The axial field there comes entirely from the twist. If $(\mathrm d\beta)_{xy}\ne0$, a field line runs along the Killing orbit through the saddle, just as a guide field runs through the X point in magnetic reconnection.

Equation~\eqref{eq:identity} also gives the flux between two field lines. On a spatial slice, choose one point on each line and join them by a curve $x^i(\lambda)$. Translating this curve along $K=\partial_z$ through a coordinate interval $L_z$ sweeps out a ribbon. Evaluating $\mathcal F$ on the tangent to the curve and on $K$ gives the derivative of $l$ along the curve,
\[
 \mathcal F_{iz}\frac{\mathrm dx^i}{\mathrm d\lambda}
 =\partial_i l\frac{\mathrm dx^i}{\mathrm d\lambda}
 =\frac{\mathrm dl}{\mathrm d\lambda}.
\]
With orientation $\mathrm d\lambda\wedge\mathrm dz$, the flux through the ribbon is
\begin{equation}
\begin{aligned}
 \Phi&=\int_{\mathrm{ribbon}}\mathcal F
 =\int_0^{L_z}\!\mathrm dz\int_{\rm start}^{\rm end}
 \mathcal F_{iz}\frac{\mathrm dx^i}{\mathrm d\lambda}\,\mathrm d\lambda\\
 &=L_z(l_{\mathrm{end}}-l_{\mathrm{start}}).
\end{aligned}
 \label{eq:flux}
\end{equation}

The signed flux per unit coordinate length is the difference in $l$ between the endpoints, independent of the shape of the joining curve. In this sense $l$ is a flux function. In translationally invariant MHD, the magnetic flux function $\psi_{\mathrm m}=A_z^{\mathrm{EM}}$ plays the same role in a $z$-independent gauge. Magnetic field lines project onto contours of $\psi_{\mathrm m}$, and the flux through a ribbon is $L_z\Delta\psi_{\mathrm m}$ \cite{PriestForbes2000}. Table~\ref{tab:analogy} summarizes the correspondence.

\begin{table*}[tbp]
\caption{Correspondence between magnetic and gravitational reconnection.}
\label{tab:analogy}
\begin{ruledtabular}
\begin{tabular}{p{0.20\textwidth}p{0.35\textwidth}p{0.37\textwidth}}
Quantity or condition & Magnetic reconnection & Vacuum spacetime with Killing symmetry\\ \hline
Poloidal flux function & $\psi_{\mathrm m}=A_z^{\mathrm{EM}}$ & Killing norm $l=\sqrt{K_\mu K^\mu}$\\[3pt]
Axial field & $B_z$ & $\mathcal B^z=\mathcal F_{xy}/\sqrt{\gamma}$\\[3pt]
Ideal transport & $u^\mu F^{\mathrm{EM}}_{\mu\nu}=0$, $u^\mu u_\mu<0$ & $u^\mu\mathcal F_{\mu\nu}=0$, $u^\mu u_\mu<0$\\[3pt]
Along an ideal flow & $u^\mu\partial_\mu\psi_{\mathrm m}=0$ & $u^\mu\partial_\mu l=0$\\[3pt]
Ideal transport fails if & $F^{\mathrm{EM}}\wedge F^{\mathrm{EM}}\ne0$, equivalently $E_i B^i\ne0$ & $\mathcal{F}\wedge\mathcal{F}\ne0$\\[3pt]
Flux through a ribbon & $\Phi_{\mathrm{EM}}=L_z\Delta\psi_{\mathrm m}$ & $\Phi=L_z\Delta l$
\end{tabular}
\end{ruledtabular}
\end{table*}

\section{Initial Data}
\label{sec:initial}

The contour $l=c$ can change its connections as the saddle value passes through $c$. To realize this configuration in vacuum, we choose a spatial metric $\gamma_{ij}$ for which $l$ has a saddle in the transverse plane. We prescribe an extrinsic curvature $k_{ij}$ that makes the saddle value rise initially. A localized twist supplies an axial field where the transverse field vanishes.

These choices must be compatible with the vacuum Einstein constraints \cite{York1971,Gourgoulhon2007}. We leave one function in the transverse metric undetermined so that we can solve the constraints while retaining the prescribed shape of the field lines.

\subsection{A saddle with localized twist}

Write $l_0(x,y)=l(0,x,y)$. To reproduce the geometry of a magnetic X point, we choose $l_0$ to increase away from the origin along $x$ and decrease along $y$. The Killing vector must remain spacelike, so $l_0$ must be positive. We satisfy both requirements by taking $\ln l_0$ to be a quadratic saddle,
\begin{equation}
 \phi(x,y)=\frac{\kappa}{2}(x^2-y^2),\qquad
 l_0(x,y)=e^{\phi(x,y)},\qquad \kappa>0.
 \label{eq:phi}
\end{equation}
Since the exponential is strictly increasing, $l_0$ and $\phi$ have the same family of contours. In particular, $l_0=c$ gives
\[
 x^2-y^2=\frac{2\ln c}{\kappa}.
\]

The saddle value is $l_s(0)=1$. For $c=1$ the separatrices $x=\pm y$ intersect at the origin. For $c>1$ the two branches of the hyperbola lie to the left and right of the saddle. For $c<1$ they lie above and below it. For fixed $c$ slightly above unity, the left and right branches can reconnect above and below the saddle as $l_s(t)$ rises through $c$.

By Eq.~\eqref{eq:bz_saddle}, an axial field at the saddle requires a nonzero value of $\partial_x\beta_y-\partial_y\beta_x$ there. The choice $\beta=\epsilon x\,\mathrm dy$ gives $(\mathrm d\beta)_{xy}=\epsilon$ near the origin. We multiply this one-form by a smooth cutoff $\chi$ so that the outer reference points start in a region free of twist. The spatial part of $\beta$ on the initial slice is then
\begin{equation}
 \beta_0=\epsilon x\,
 \chi\!\left(\frac{x^2+y^2}{a_0^2}\right)\mathrm dy.
 \label{eq:guide}
\end{equation}
Here $\epsilon$ sets the twist amplitude and $a_0$ the outer radius of the twisted region. With $r^2=x^2+y^2$, the cutoff preserves the linear profile for $r\le a_0/2$ and sets $\beta_0$ to zero for $r\ge a_0$. To interpolate smoothly between the two regions, we use a standard cutoff construction from differential geometry~\cite{Lee2013}. With $s=r^2/a_0^2$, we take
\begin{equation}
\chi(s)=
\begin{cases}
1, & s\leq \dfrac14,\\[5pt]
\displaystyle
\frac{1}{1+\exp\!\left(\dfrac{1}{1-\xi}-\dfrac{1}{\xi}\right)},
& \tfrac14<s<1,\;\xi=\tfrac{4s-1}{3},\\[10pt]
0, & s\geq1.
\end{cases}
\label{eq:cutoff}
\end{equation}

The axial field follows by differentiating $\mathcal A_y=\epsilon l_0 x\chi$. In the core, $\chi=1$ and $\partial_x l_0=\kappa x l_0$, so
\begin{equation}
\begin{aligned}
 \left.\mathcal F_{xy}\right|_{t=0}&=\epsilon\,\partial_x(l_0x\chi)\\
 &=\epsilon l_0(1+\kappa x^2)\quad (r\le a_0/2).
\end{aligned}
 \label{eq:Fxy_core}
\end{equation}

At the origin $\beta_0$ vanishes, yet its derivative gives $\mathcal F_{xy}=\epsilon$. For $r\ge a_0$, $\mathcal F_{xy}=0$ and $z$ stays constant along each field line. In the transition region the derivative of the cutoff also contributes to the axial field.

The functions $l_0$ and $\beta_0$ now fix the initial field-line directions. To specify the spatial metric, we must also assign proper lengths to displacements orthogonal to the Killing orbits. We describe the local length scale in the transverse plane by an unknown function $\sigma(x,y)$ and take
\begin{equation}
 \gamma_{ij}\mathrm dx^i\mathrm dx^j
 =e^{2\sigma(x,y)}(\mathrm dx^2+\mathrm dy^2)
 +l_0^2(\mathrm dz+\beta_0)^2.
 \label{eq:gamma}
\end{equation}

For this metric $\sqrt{\gamma}=e^{2\sigma}l_0$. Varying $\sigma$ changes proper distances, but in Eq.~\eqref{eq:fieldline_vector} it rescales all three coordinate components of the magnetic field by the same factor. We can thus determine $\sigma$ from the constraints without changing the paths of the field lines in these coordinates.

\subsection{Reduction of the vacuum constraints}

The spatial metric fixes the initial shape of the field lines. To make the saddle value rise, we must also specify the initial rate of change of $l$. The extrinsic curvature provides this information. We use geodesic slicing with unit lapse and zero shift, so that $t$ measures proper time along the normal observers' worldlines. Our sign convention for the extrinsic curvature is
\begin{equation}
 k_{ij}=\frac12\mathcal L_n\gamma_{ij}
 =\frac12\partial_t\gamma_{ij},
 \label{eq:k_convention}
\end{equation}
where $n^\mu$ is the future-directed unit normal. This sign is opposite to the one often used in the Arnowitt--Deser--Misner (ADM) equations. Since $\gamma_{zz}=l^2$, Eq.~\eqref{eq:k_convention} gives
\[
 k_{zz}\big|_{t=0}=l_0\,\partial_t l\big|_{t=0}.
\]
A positive $k_{zz}$ at the saddle therefore makes $l_s$ rise initially.

To confine the initial expansion to the symmetry direction, we set $\partial_t\sigma=\partial_t\beta_I=0$ and $\partial_t l=H$ on the initial slice, with $H$ a positive constant. Only the factor $l^2$ in the axial part of the metric then has a nonzero time derivative. Thus
\[
 k_{ij}\,\mathrm dx^i\mathrm dx^j=Hl_0(\mathrm dz+\beta_0)^2.
\]
Using $K_i\,\mathrm dx^i=l_0^2(\mathrm dz+\beta_0)$ on this slice gives
\begin{equation}
 k_{ij}=\frac{H}{l_0^3}K_i K_j,
 \qquad H>0.
 \label{eq:k}
\end{equation}
The eigenvalue of $k^i{}_j$ along $K$ is $H/l_0$, the fractional rate of increase of proper length in that direction. Both transverse eigenvalues vanish. This rank-one form simplifies the vacuum constraints.

The vacuum Hamiltonian and momentum constraints are
\begin{equation}
 {}^{(3)}R+(k^m{}_m)^2-k_{ij}k^{ij}=0,
 \qquad
 D_jk^{ij}-D^i(k^m{}_m)=0,
 \label{eq:constraints}
\end{equation}
where $D_i$ is the covariant derivative compatible with $\gamma_{ij}$ and $ {}^{(3)}R$ is the spatial scalar curvature. Since there is only one nonzero eigenvalue, both $(k^m{}_m)^2$ and $k_{ij}k^{ij}$ equal $H^2/l_0^2$. They cancel in the Hamiltonian constraint, leaving $ {}^{(3)}R=0$.

The momentum constraint involves spatial derivatives of the extrinsic curvature. In taking the divergence of $k^{ij}=HK^iK^j/l_0^3$, we use $K^jD_jl_0=0$ and $D_jK^j=0$. The only derivative left is $K^jD_jK^i$, which follows from the spatial Killing equation,
\[
 K^j D_j K_i=-K^j D_i K_j=-\frac12D_i(l_0^2).
\]
Substitution gives
\begin{equation}
 D_jk^{ij}=\frac{H}{l_0^3}K^jD_jK^i
 =D^i\!\left(\frac{H}{l_0}\right)=D^i(k^m{}_m).
 \label{eq:k_identities}
\end{equation}
This proves the momentum constraint and explains why we chose $H$ to be constant. Allowing $H$ to vary with $x$ and $y$ would add a term $D^iH/l_0$ to $D^i(k^m{}_m)$. There is no compensating term in $D_jk^{ij}$ because $K^jD_jH=0$. For this purely axial expansion the momentum constraint therefore requires the same initial $\partial_t l$ everywhere.

\subsection{Solving the Hamiltonian constraint}

With $l_0$ and $\beta_0$ fixed, the curvature of the transverse metric must balance the contributions of the Killing norm and the twist to the spatial scalar curvature. Writing $h_{IJ}=e^{2\sigma}\delta_{IJ}$, we have
\[
 {}^{(3)}R=R[h]-2\frac{\Delta_h l_0}{l_0}
 -\frac{l_0^2}{4}(\mathrm d\beta_0)_{IJ}(\mathrm d\beta_0)^{IJ},
\]
where $R[h]$ and $\Delta_h$ are the scalar curvature and Laplacian of $h$, and $h^{IJ}$ raises the indices on $\mathrm d\beta_0$. Define $\Delta_0=\partial_x^2+\partial_y^2$. In two dimensions $R[h]=-2e^{-2\sigma}\Delta_0\sigma$ and $\Delta_h l_0=e^{-2\sigma}\Delta_0l_0$. Equation~\eqref{eq:guide} gives $(\mathrm d\beta_0)_{xy}=\epsilon\,\partial_x(x\chi)$. The condition $ {}^{(3)}R=0$ then reads
\begin{equation}
 \Delta_0\sigma+\frac{\Delta_0 l_0}{l_0}
 =-\frac{\epsilon^2l_0^2}{4}e^{-2\sigma}
 \big[\partial_x(x\chi)\big]^2.
 \label{eq:R3}
\end{equation}

To isolate the effect of twist on the transverse geometry, first set $\epsilon=0$. The function $\phi$ in Eq.~\eqref{eq:phi} is harmonic, so $l_0=e^\phi$ gives
\[
 \frac{\Delta_0 l_0}{l_0}
 =(\partial_x\phi)^2+(\partial_y\phi)^2
 =\Delta_0\!\left(\frac{\phi^2}{2}\right).
\]
It follows that $\sigma=-\phi^2/2$ solves Eq.~\eqref{eq:R3} in the absence of twist.

We keep the boundary geometry fixed as we vary the twist amplitude. Let $\Omega$ be a bounded transverse domain containing the support of $\beta_0$ in its interior. Writing the correction to the untwisted solution as $w$, we set
\begin{equation}
 \sigma=-\frac{\phi^2}{2}+w,
 \label{eq:sigma}
\end{equation}
so that $-\Delta_0(\phi^2/2)$ cancels $\Delta_0 l_0/l_0$ in Eq.~\eqref{eq:R3}. The factor $l_0^2e^{-2\sigma}$ becomes $e^{2\phi+\phi^2-2w}$. The constraints thus reduce to a single semilinear elliptic equation with homogeneous boundary data,
\begin{equation}
\begin{aligned}
 \Delta_0 w&=-\frac{\epsilon^2}{4}e^{2\phi+\phi^2-2w}
 \big[\partial_x(x\chi)\big]^2,\\
 w|_{\partial\Omega}&=0 .
\end{aligned}
 \label{eq:w}
\end{equation}

On a smooth connected domain, Eq.~\eqref{eq:w} has a unique nonnegative solution. Write the equation as $-\Delta_0w=S e^{-2w}$, where $S\ge0$ is the source evaluated at $w=0$. Let $v$ solve $-\Delta_0v=S$ with the same zero boundary data. By the maximum principle, $v\ge0$ and hence $S e^{-2v}\le S$. Thus $0$ and $v$ are a subsolution and a supersolution, respectively, and a solution exists between them. Since the source is nonincreasing in $w$, the comparison principle gives uniqueness \cite{GilbargTrudinger2001}.

The bound $0\le w\le v$ also fixes the order of the correction to the transverse metric. For a fixed domain and cutoff, $S$ and hence $v$ scale as $\epsilon^2$. The correction $w$ is therefore $O(\epsilon^2)$, whereas the axial field at the saddle already appears at first order in $\epsilon$ by Eq.~\eqref{eq:Fxy_core}.

\subsection{Failure of ideal transport near the saddle}

We can now evaluate the two terms in Eq.~\eqref{eq:Fsplit} for initial data that satisfy the vacuum constraints. At the initial saddle $(t,x,y)=(0,0,0)$, $l_0=1$ and both transverse derivatives of $l$ vanish. The expansion gives $\mathrm dl=H\,\mathrm dt$. The twist gives $\mathrm d\beta_0=\epsilon\,\mathrm dx\wedge\mathrm dy$ even though $\beta_0=0$ there. In geodesic slicing $\beta_t=0$, and we have set $\partial_t\beta_I=0$ initially. The two terms of Eq.~\eqref{eq:Fsplit} thus supply the $tz$ and $xy$ components, respectively,
\begin{equation}
\begin{aligned}
 \mathcal{F}\big|_{(0,0,0)}
 &=H\,\mathrm dt\wedge\mathrm dz
   +\epsilon\,\mathrm dx\wedge\mathrm dy,\\
 (\mathcal{F}\wedge \mathcal{F})\big|_{(0,0,0)}
 &=2H\epsilon\,
   \mathrm dt\wedge\mathrm dx\wedge\mathrm dy\wedge\mathrm dz.
\end{aligned}
\label{eq:core}
\end{equation}

For $H\epsilon\ne0$ the four-form is nonzero at the initial saddle and, by continuity, in a spacetime neighborhood of it. The criterion of Sec.~\ref{sec:freezing} rules out ideal transport throughout this neighborhood.

At the saddle itself, Eq.~\eqref{eq:l_advected} explains the role of expansion. An observer following an ideal flow must keep $l$ constant. Since the transverse gradient of $l$ vanishes there, no spatial motion can offset the increase in $l$ due to expansion. The $z$ component of the ideal transport condition reduces to $u^tH=0$. For $H\ne0$ this is impossible along a timelike trajectory, even without twist. The twist keeps the axial field nonzero, so a field line passes through the saddle along the symmetry direction.

\section{Vacuum Evolution and Field-Line Connectivity}
\label{sec:evolution}

The local failure of ideal transport near the initial saddle allows field lines to change their connections. To determine whether they do so as the vacuum geometry evolves, we trace field lines from the same moving reference points on successive slices. We verify that the reference points follow ideal trajectories to rule out a change in pairing caused by their slipping across field lines.

\subsection{Vacuum evolution}

Smooth initial data satisfying the vacuum Einstein constraints determine a unique maximal globally hyperbolic development up to isometry \cite{FouresBruhat1952,ChoquetBruhatGeroch1969}. In our model, the extrinsic curvature fixes the initial rate of change of the saddle value. To find when the saddle value reaches the threshold, we evolve the metric in geodesic slicing. With the sign convention of Eq.~\eqref{eq:k_convention}, the vacuum ADM equations are
\begin{equation}
\begin{aligned}
 \partial_t\gamma_{ij} &= 2k_{ij},\\
 \partial_t k_{ij}
 &= -{}^{(3)}R_{ij}
    +2k_{im}\gamma^{mn}k_{nj}
    -(k^m{}_m)k_{ij},
\end{aligned}
\label{eq:adm}
\end{equation}
where $ {}^{(3)}R_{ij}$ is the spatial Ricci tensor. Even though the scalar curvature vanishes initially, the individual components of the Ricci tensor can be nonzero and drive the evolution of $k_{ij}$. We use the rank-one form in Eq.~\eqref{eq:k} only for the initial data and evolve all components of $\gamma_{ij}$ and $k_{ij}$.

\begin{figure*}[t]
\centering
\includegraphics[width=0.89\textwidth]{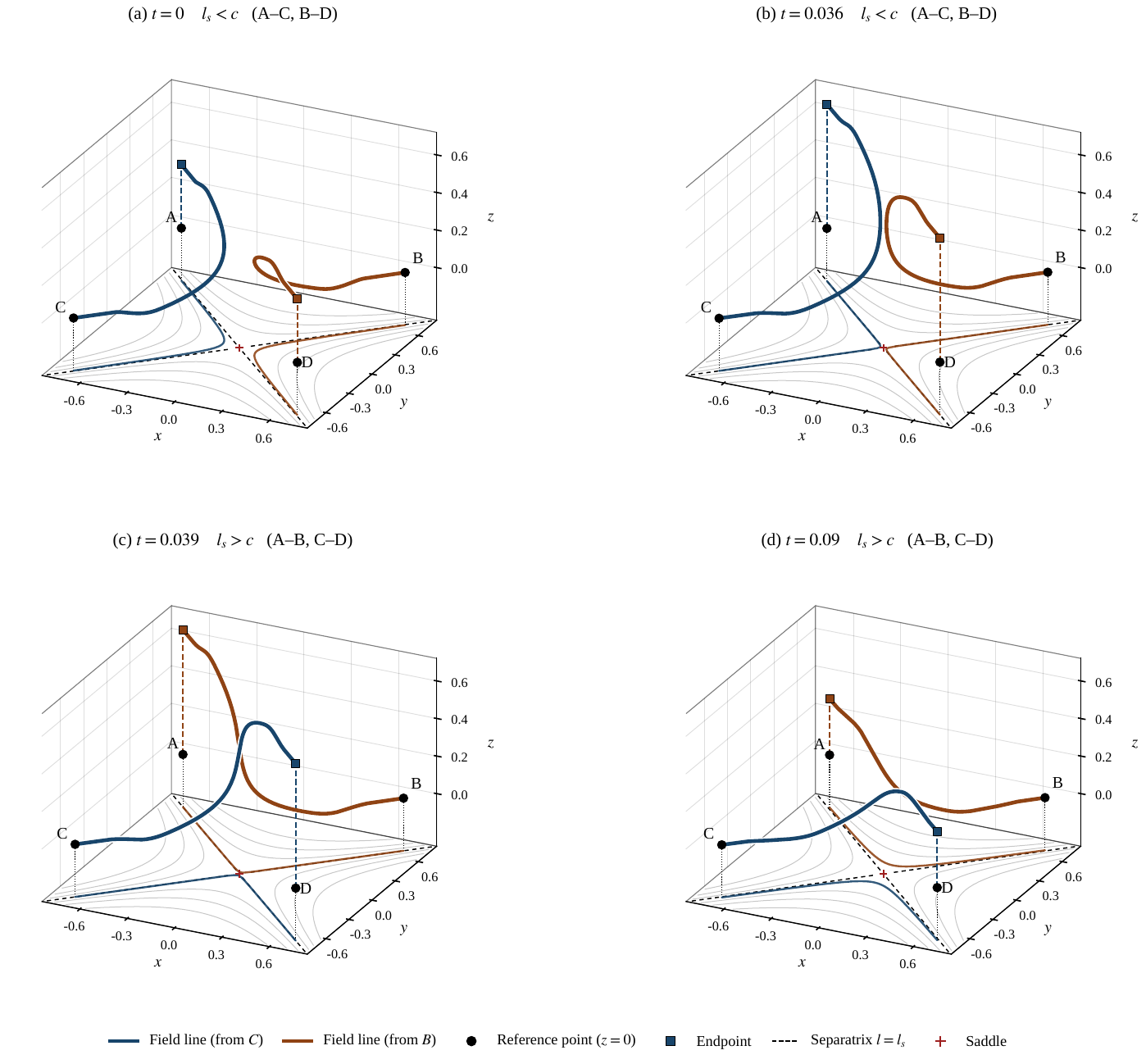}
\caption{Exchange of connections for $\epsilon=0.10$. Black dots mark the reference points at $z=0$. The blue and brown field lines start at $C$ and $B$, respectively. Squares mark the endpoints on the corresponding Killing orbits. Vertical dashed segments show the axial displacement $\Delta z$. The base shows the projected lines, contours of $l$ (thin curves), the separatrices $l=l_s$ (black dashed lines), and the saddle (red cross). Between panels (b) and (c), $l_s$ rises through the threshold $c=1.006$. The blue line then ends above $D$ and the brown line above $A$, reversing the original pairing.\textsuperscript{\ref{fn:animation}}}
\label{fig:trace}
\end{figure*}

To examine the effect of twist, we fix $\kappa=1$, $a_0=0.8$, and $H=0.16$ and consider three amplitudes, $\epsilon=0.05$, $0.10$, and $0.15$. For each amplitude we solve Eq.~\eqref{eq:w} iteratively on a $241\times241$ grid covering $[-1.5,1.5]^2$. We evolve Eq.~\eqref{eq:adm} to $t=0.09$ using second-order centered differences in space and a second-order Runge--Kutta method with $\Delta t=0.003$. At the outer boundary, the fields retain their initial values.

The initial data and boundary conditions are invariant under a half turn about the $z$ axis. This symmetry persists during the evolution, so $l(t,x,y)=l(t,-x,-y)$ and the origin remains a stationary point. The initial saddle is nondegenerate and hence persists for a short time. We can therefore track its value at the origin, $l_s(t)=l(t,0,0)$.

On each slice we obtain $l=\sqrt{\gamma_{zz}}$ and $\mathcal A_I=\gamma_{Iz}/l$ from the metric. Absorbing the volume factor in Eq.~\eqref{eq:fieldline_vector} into the parameter $s$ along a field line gives
\begin{equation}
 \frac{\mathrm d(x,y,z)}{\mathrm ds}
 =
 \left(\partial_y l,\,-\partial_x l,\,\mathcal F_{xy}\right).
 \label{eq:line}
\end{equation}
The first two components determine the path in the transverse plane. The third gives the change in $z$ along that path.

\subsection{Exchange of connections}

Initially $l_s(0)=1$ and $\dot l_s(0)=H>0$, where a dot denotes a derivative with respect to $t$. To observe the exchange early in the evolution, we choose a threshold slightly above the initial saddle value and trace two field lines with $l=c=1.006$. From $l_s(t)=1+Ht+O(t^2)$, we estimate the crossing time $t_c$ to be $(c-1)/H=0.0375$.

At $z=0$ the contour $l=c$ intersects each of the lines $y=\pm0.7$ twice. From left to right, we call the upper intersections $A$ and $B$ and the lower ones $C$ and $D$. These four reference points start outside the support of the twist. Their $x$ coordinates change as the metric evolves.

A field line can change height as it crosses the twisted region. We write $C\to A$ when the field line from $C$ reaches the Killing orbit through $A$, a straight line parallel to the $z$ axis. The projection of the field line connects $C$ to $A$, even if the endpoint lies above or below $A$.

By translational symmetry, a constant shift along $z$ preserves the ideal transport conditions in Eq.~\eqref{eq:frozen}, so it suffices to check the four trajectories at $z=0$. Each reference point moves at fixed $y$ and $z$. Differentiating $l(t,x(t),y)=c$ gives its velocity $v^x=\mathrm dx/\mathrm dt$ and the squared norm of its tangent $u=\partial_t+v^x\partial_x$,
\begin{equation}
 v^x=-\frac{\partial_t l}{\partial_x l},\qquad
 u_\mu u^\mu=-1+\gamma_{xx}(v^x)^2 .
 \label{eq:velocity}
\end{equation}

Keeping $l=c$ along each trajectory ensures that $u^\mu\mathcal F_{\mu z}=0$ by Eq.~\eqref{eq:identity}. We verify numerically that all four trajectories remain timelike and that the remaining components of $u^\mu\mathcal F_{\mu\nu}$ vanish to numerical accuracy throughout the evolution.

On each slice we determine the pairings by following the two branches of $l=c$ from $C$ and $B$ until they first return to $|y|=0.7$. Direct integration of all three coordinates in Eq.~\eqref{eq:line} can also give the same results.

Figure~\ref{fig:trace} shows the evolution for $\epsilon=0.10$. At $t=0.036$ the lines pass to the left and right of the saddle, connecting $C\to A$ and $B\to D$ [panel (b)]. At $t=0.039$ they pass below and above it, connecting $C\to D$ and $B\to A$ [panel (c)]. Between these slices $l_s$ rises through $c$. Linear interpolation gives a crossing time of about $0.0375$, consistent with our estimate.

In Fig.~\ref{fig:trace}(b), the blue line from $C$ ends above $A$.%
\footnotetext{\label{fn:animation}\raggedright A GIF animation can be found at \url{https://raw.githubusercontent.com/irosphis/gravitational-reconnection/v1.1.0/media/figure1.gif}.}
We follow this endpoint along an ideal trajectory by keeping its $z$ coordinate fixed while its projection moves with $A$. In panel (c) the transported endpoint is still above $A$, but the blue line from $C$ now ends above $D$. Thus $C$ has lost its connection to the original endpoint even though both follow ideal trajectories.

At the saddle $\mathcal F_{Iz}=\partial_I l=0$. With the orientation in Eq.~\eqref{eq:core}, the coefficient of $\mathcal F\wedge\mathcal F$ there is $2(\partial_t l)\mathcal F_{xy}$. This product is nonzero on both slices bracketing the exchange, ruling out ideal transport at the saddle.

\subsection{Axial displacement near the saddle}

In Fig.~\ref{fig:trace} the four reference points stay at $z=0$, while the squares marking the endpoints rise and then fall. The height of each square gives the axial displacement $\Delta z=z_{\rm end}-z_{\rm start}$ along the field line on that slice.

Equation~\eqref{eq:line} explains this behavior. Near the saddle the transverse field weakens while the axial field remains nonzero. The closer a line comes to the saddle, the farther it extends along $z$ for a given distance in projection.

To estimate $\Delta z$, we first determine how close the projection comes to the saddle. On the four slices in Fig.~\ref{fig:trace}, $\partial_x^2 l$ and $\partial_y^2 l$ at the origin differ from their initial values by less than $1\%$. We therefore retain the initial quadratic terms and allow the saddle value to evolve,
\begin{equation}
 l(t,x,y)\approx l_s(t)
 +\frac{\kappa}{2}(x^2-y^2).
 \label{eq:saddle_expansion}
\end{equation}
In this quadratic model, the contour $l=c$ is a hyperbola for $l_s\ne c$. Its closest points to the saddle lie on a coordinate axis. The contour equation and the minimum transverse coordinate distance $r_{\min}$ are
\begin{equation}
 x^2-y^2=\frac{2[c-l_s(t)]}{\kappa},
 \qquad
 r_{\min}(t)=
 \sqrt{\frac{2|c-l_s(t)|}{\kappa}}.
 \label{eq:rmin}
\end{equation}

The sign of $c-l_s$ determines the pairing in Fig.~\ref{fig:trace}, while its magnitude determines $r_{\min}$. For $c>l_s$ the branches open along the $x$ axis, one on either side of the saddle. For $c<l_s$ they open along the $y$ axis, one above and one below. The exchange thus follows from the local geometry of a contour passing through a nondegenerate saddle \cite{Milnor1963}.

\begin{figure}[t]
\centering
\includegraphics[width=0.9\columnwidth]{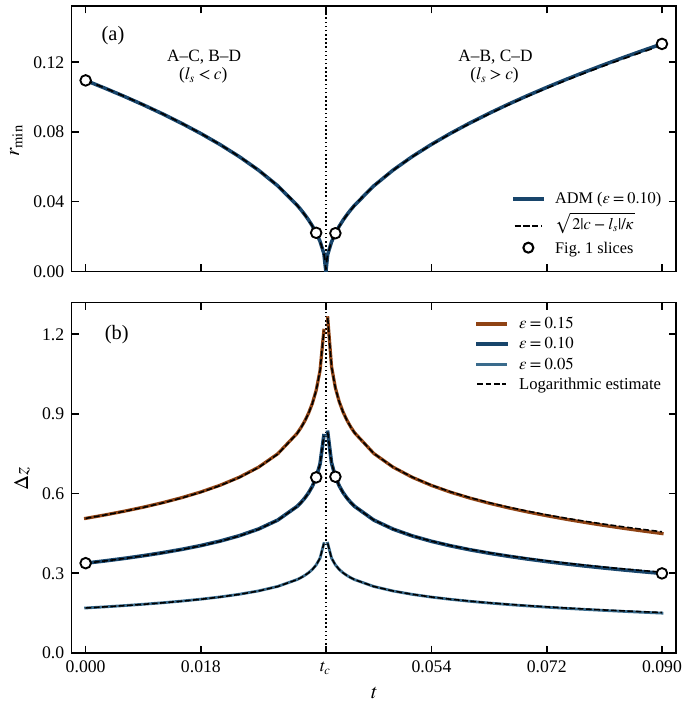}
\caption{Closest approach to the saddle and axial displacement. Solid curves show the numerical results and dashed curves the local estimates. Circles mark the four times in Fig.~\ref{fig:trace}. The vertical dotted line marks $t_c$ for $\epsilon=0.10$. (a) Minimum transverse coordinate distance $r_{\min}$ for $\epsilon=0.10$ [Eq.~\eqref{eq:rmin}]. The branches meet at the limiting point $(t_c,0)$, with $t_c$ inferred by interpolating $l_s$ across the threshold. (b) Axial displacement $\Delta z$ of the line from $C$ for three twist amplitudes [Eq.~\eqref{eq:dz_scaling}].}
\label{fig:scaling}
\end{figure}

Before the exchange the branch from $C$ lies on the left, with $x=-\sqrt{y^2+r_{\min}^2}$. Equation~\eqref{eq:line} gives $\mathrm dz/\mathrm dy=-\mathcal F_{xy}/\partial_x l$. Choose a fixed interval $|y|\le Y$ around the closest point within the region where the quadratic approximation holds. Replacing $\partial_x l$ by $\kappa x$ and $\mathcal F_{xy}$ by its saddle value gives the contribution of this segment to $\Delta z$,
\[
 \frac{\mathcal F_{xy}(t,0,0)}{\kappa}
 \int_{-Y}^{Y}\frac{\mathrm dy}{\sqrt{y^2+r_{\min}^2}}
 \approx\frac{2\mathcal F_{xy}(t,0,0)}{\kappa}
 \ln\frac{2Y}{r_{\min}}
\]
for $r_{\min}\ll Y$. After the exchange the branch from $C$ lies below the saddle, with $y=-\sqrt{x^2+r_{\min}^2}$. Integrating $\mathrm dz/\mathrm dx=\mathcal F_{xy}/\partial_y l$ gives the same integral with $x$ in place of $y$. Since $r_{\min}\propto |c-l_s|^{1/2}$ by Eq.~\eqref{eq:rmin}, the quadratic approximation gives the same leading logarithm on both sides of the exchange,
\begin{equation}
 \Delta z(t)=
 \frac{\mathcal F_{xy}(t,0,0)}{\kappa}
 \ln\!\left(\frac{C_0}{|c-l_s(t)|}\right)
 +O(1).
 \label{eq:dz_asymptotic}
\end{equation}
The constant $C_0>0$ depends on the size of the local region. The bounded term includes the contribution from the rest of the line. In Figs.~\ref{fig:trace}(b) and \ref{fig:trace}(c), $c-l_s$ has opposite signs but nearly equal magnitudes. This accounts for the similar endpoint heights despite the change in pairing.

At $l_s=c$ the projection of the line from $C$ approaches the saddle along a separatrix. In three dimensions the line asymptotically approaches the axial field line through the saddle, known as the separator \cite{Comisso2026}. It never reaches the orbit of another reference point at finite $z$.

To compare the estimate with the numerical results, we use the initial displacement as a reference. Over the short interval of interest we treat $\mathcal F_{xy}(t,0,0)$ and the contribution from the outer part of the line as slowly varying. Subtracting the initial value in Eq.~\eqref{eq:dz_asymptotic} then eliminates $C_0$ to leading order and gives
\begin{equation}
 \Delta z(t)-\Delta z(0)
 \approx
 \frac{\mathcal F_{xy}(t,0,0)}{\kappa}
 \ln\!\left|
 \frac{c-l_s(0)}{c-l_s(t)}
 \right|.
 \label{eq:dz_scaling}
\end{equation}
The minimum distance in Fig.~\ref{fig:scaling}(a) agrees with Eq.~\eqref{eq:rmin}. To obtain the dashed curves in panel (b), we evaluate Eq.~\eqref{eq:dz_scaling} with the numerical values of $l$ and $\mathcal F_{xy}$ at the saddle and add back $\Delta z(0)$. For all three twist amplitudes, the displacement shows the predicted logarithmic growth near the crossing. Its magnitude is approximately proportional to $\epsilon$.

\subsection{Gravitational reconnection rate}

To measure the reconnection rate, we calculate how much flux changes connectivity per unit time. A ribbon joining two outer reference points has zero net flux because both have $l=c$. The separatrices, however, have $l=l_s(t)$. We therefore join an outer reference point to the saddle and translate the connecting curve along $z$ through a coordinate interval $L_z$. By Eq.~\eqref{eq:flux}, the signed flux through this ribbon is
\begin{equation}
 \Phi(t)=L_z\,[l_s(t)-c].
 \label{eq:Phi_saddle}
\end{equation}
The outer end follows an ideal trajectory and retains $l=c$. At the other end, ideal transport fails and $l_s$ varies. The flux changes sign as $l_s$ crosses $c$.

As $l_s$ rises by $\mathrm dl_s$, the contours between the old and new saddle values switch from opening along $x$ to opening along $y$. They carry a flux $L_z|\mathrm dl_s|$. We therefore measure the gravitational reconnection rate by the magnitude of the flux derivative \cite{Comisso2026}. For fixed $c$ and $L_z$,
\begin{equation}
 \left|\frac{\mathrm d\Phi}{\mathrm dt}\right|
 =L_z\,|\dot l_s(t)|.
 \label{eq:rate}
\end{equation}
The electric field along the separator gives the same rate. Since the transverse gradient of $l$ vanishes at the saddle, $\dot l_s=\partial_t l=\mathcal F_{tz}$ there. Translational symmetry makes $\mathcal F_{tz}$ independent of $z$, so the signed flux derivative is
\begin{equation}
 \frac{\mathrm d\Phi}{\mathrm dt}
 =\int_0^{L_z}\mathcal{F}_{tz}(t,0,0)\,\mathrm dz
 =L_z\,\dot l_s(t).
 \label{eq:separator_integral}
\end{equation}

In geodesic slicing the normal observers measure $\mathcal E^\mu=n_\lambda\mathcal F^{\mu\lambda}$, so $\mathcal F_{tz}=-\mathcal E_z$. Along the separator the unit tangent in the positive $z$ direction is $K^\mu/l_s$ and the proper length element is $l_s\,\mathrm dz$. Hence
\[
 \mathcal F_{tz}\,\mathrm dz
 =-\mathcal E_z\,\mathrm dz
 =-\frac{\mathcal E_\mu K^\mu}{l_s}\,(l_s\,\mathrm dz).
\]
Equation~\eqref{eq:separator_integral} thus gives minus the line integral of the parallel electric field, as in magnetic reconnection \cite{Schindler1988,Hesse1988}.

The reconnection rate per unit coordinate length is $|\dot l_s|=|k_{zz}|_{\rm saddle}/l_s$. The axial displacement diverges logarithmically as $|c-l_s|$ tends to zero. The reconnection rate remains finite if $l_s$ crosses $c$ with finite slope.







\section{Conclusion}
\label{sec:conclusion}

In this paper, we construct a model of gravitational reconnection in a vacuum spacetime with translational symmetry. The symmetry selects the gravitational potential, and the Killing norm $l$ relates the geometry of the field lines to flux transport. A field line projects onto a contour of $l$, and each reference point moving with an ideal flow retains its value of $l$. By tracing the separate branches of a single contour, we can therefore determine which reference points are connected in projection.

Our initial data satisfy the vacuum Einstein constraints. Expansion along the symmetry direction raises the saddle value, and a localized twist keeps the axial field nonzero at the saddle. Together they give $\mathcal F\wedge\mathcal F\ne0$ near the initial saddle and rule out ideal transport there. In the numerical evolution this condition also holds at the saddle on the two slices bracketing the exchange.

As the saddle value rises through the threshold $c$, the projected connections change from $C\to A$ and $B\to D$ to $C\to D$ and $B\to A$. The four reference trajectories are timelike and satisfy the ideal transport condition to numerical accuracy on every sampled slice. The sign of $c-l_s$ determines the pairing, while the axial displacement $\Delta z$ grows logarithmically as $|c-l_s|$ decreases. The reconnection rate depends on how rapidly the saddle value changes and remains finite on both slices bracketing the exchange.

We have considered vacuum spacetimes to investigate whether gravitational dynamics alone can lead to a breakdown of flux freezing. Although the present model is a toy model with translational symmetry, the basic geometric ingredients responsible for this breakdown may also arise in more realistic dynamical spacetimes.

Magnetic reconnection provides an efficient mechanism for converting magnetic energy into plasma kinetic and thermal energy. It is therefore natural to ask whether gravitational reconnection plays a similar role in strong gravitational fields. In vacuum, it would be interesting to investigate the possible link between gravitational reconnection and gravitational wave emission, particularly during black hole mergers. Extending the present analysis to spacetimes containing matter would also allow us to explore how changes in gravitational field-line connectivity affect the exchange of energy and momentum between gravity and matter. Whether gravitational reconnection leaves observable signatures in astrophysical systems remains an open question.

\begin{acknowledgments}
We thank Haihao Shi, Zhengyang Huang, and Yangyu Liu for helpful discussions at early time. This work was supported by the National SKA Program of China (Grants Nos.\ 2022SKA0110200 and 2022SKA0110203). This work was also supported by Xiaofeng Yang's ZHISHAN Distinguished Professor startup funding of Henan University.

AI use: Although this idea has been around for a long time, it would have been difficult to complete the work without AI assistance. We used GPT-6 Astra and Gemini Carbon for some formal derivations, verification, and coding assistance. However, we can ensure that all writing and code have been verified by the authors.
\end{acknowledgments}

\bibliographystyle{apsrev4-2}
\bibliography{references}

\end{document}